\documentclass[10pt]{article}
\usepackage[preprint]{tmlr}

\usepackage{amsmath,amsfonts,bm}

\def\eqref#1{equation~\ref{#1}}

\def\1{\bm{1}}

\DeclareMathAlphabet{\mathsfit}{\encodingdefault}{\sfdefault}{m}{sl}
\SetMathAlphabet{\mathsfit}{bold}{\encodingdefault}{\sfdefault}{bx}{n}

\usepackage{hyperref}
\usepackage{url}
\usepackage{booktabs}
\usepackage{graphicx}
\usepackage{amsmath,amssymb,amsthm}
\usepackage{multirow}
\usepackage{xcolor}
\usepackage{enumitem}

\newtheorem{theorem}{Theorem}
\newtheorem{proposition}{Proposition}

\newtheorem{corollary}{Corollary}
\newtheorem{definition}{Definition}

\newcommand{\FactTotalCells}{288}
\newcommand{\FactDedupCells}{90}
\newcommand{\FactSolvableCount}{228}
\newcommand{\FactSolvablePct}{79.2\%}
\newcommand{\FactControlCells}{72}
\newcommand{\FactPGC}{79.2\%}
\newcommand{\FactPSolvableCov}{100.0\%}

\newcommand{\FactBOneDup}{25.0\%}
\newcommand{\FactPartialAllDup}{75.0\%}
\newcommand{\FactPartialNonGDup}{100.0\%}
\newcommand{\FactBOneFalseClaim}{24.2\%}

\newcommand{\FactBFourGC}{50.0\%}

\newcommand{\MainTotalFamilies}{120}
\newcommand{\MainSolvableFamilies}{103}
\newcommand{\MainPGC}{85.8\%}

\newcommand{\MainBFiveGC}{68.3\%}
\newcommand{\MainBFivePlusGC}{77.5\%}
\newcommand{\MainBSixGC}{74.2\%}
\newcommand{\MainBOneDup}{95.8\%}

\newcommand{\BootPMinusBFiveGC}{17.5\%}
\newcommand{\BootPMinusBFiveGCLo}{10.8\%}
\newcommand{\BootPMinusBFiveGCHi}{24.2\%}
\newcommand{\BootPMinusBFivePlusGC}{8.3\%}
\newcommand{\BootPMinusBFivePlusGCLo}{4.2\%}
\newcommand{\BootPMinusBFivePlusGCHi}{13.3\%}

\newcommand{\BootMutuallySolvedCount}{82}

\newcommand{\BootMutuallySolvedBFivePlusCount}{93}
\newcommand{\BootPReadOnBFivePlusMean}{1.68}
\newcommand{\BootBFivePlusReadMean}{2.19}
\newcommand{\BootPMinusBFivePlusReadDiff}{-0.51}
\newcommand{\BootPMinusBFivePlusReadLo}{-0.68}
\newcommand{\BootPMinusBFivePlusReadHi}{-0.35}
\newcommand{\BootPDisclosedMean}{2.67}
\newcommand{\BootBFiveDisclosedMean}{5.06}
\newcommand{\BootPMinusBFiveDiscDiff}{-2.39}
\newcommand{\ScaleNTwentyFourPCompleted}{0}
\newcommand{\ScaleNTwentyFourTotal}{8}

\newcommand{\ScaleNSixSpeedup}{7.9}
\newcommand{\ScaleNEightSpeedup}{11.4}
\newcommand{\ScaleNEightPNodes}{1559}
\newcommand{\ScaleNEightBSevenNodes}{2077}
\newcommand{\ScaleNEightStateRatio}{1.33}
\newcommand{\ScaleNEightWorldOpRatio}{4.5}
\newcommand{\ScaleNEightPKiB}{51.4}
\newcommand{\ScaleNEightBSevenKiB}{98.5}
\newcommand{\ScaleNTwelvePCompleted}{8}
\newcommand{\ScaleNTwelveBSevenCompleted}{1}
\newcommand{\ScaleNSixteenPCompleted}{2}
\newcommand{\ScaleNSixteenBSevenCompleted}{0}
\newcommand{\ScaleMeanVerifyMs}{16.73}
\newcommand{\RQFourLiveCLICalls}{291}
\newcommand{\RQFourUniqueCases}{24}

\newcommand{\RQFourClosedReused}{45}
\newcommand{\RQFourClosedRepairCalls}{3}

\newcommand{\RQFourMCPAdmOnlyGC}{51.0\%}

\newcommand{\RQFourMCPMixedFalseAbstain}{41.7\%}
\newcommand{\RQFourMCPUAdmOnlyGC}{50.0\%}

\newcommand{\RQFourUGOnlyAdmGC}{65.6\%}
\newcommand{\RQFourUGOnlyMixedGC}{100.0\%}
\newcommand{\RQFourUGOnlyMixedAbstain}{0.0\%}
\newcommand{\RQFourBootUGMinusMCP}{14.6\%}
\newcommand{\RQFourBootUGMinusMCPLo}{5.2\%}
\newcommand{\RQFourBootUGMinusMCPHi}{25.0\%}
\newcommand{\RQFourBootKZeroMinusUG}{4.2\%}
\newcommand{\RQFourBootKZeroMinusUGLo}{0.0\%}
\newcommand{\RQFourBootKZeroMinusUGHi}{11.5\%}

\newcommand{\RQFourAdmOnlyGC}{69.8\%}

\newcommand{\RQFourAdmPlusKZeroGC}{75.0\%}
\newcommand{\RQFourAdmPlusKZeroSolvable}{100.0\%}

\newcommand{\ModelGPTMCPAdmGC}{52.1\%}

\newcommand{\ModelGrokMCPAdmGC}{50.0\%}

\title{What Must an Agent Know Before Switching Tools?\\ Certified Recovery after Partial Batch Execution}

\author{\name Jiapeng Li \email jiapengli@microsoft.com \\
      \addr Microsoft}

\newcommand{\sys}{\textsc{Atos-K0}}
\newcommand{\CodeURL}{\url{https://github.com/jaxblack/agent-transaction-os}}
\newcommand{\CodeCite}{~\citep{atos2026code}}
\def\month{12}
\def\year{2026}
\def\openreview{\url{https://openreview.net/forum?id=XXXX}}

\begin{document}
\maketitle

\begin{abstract}
When an agent's batch tool call times out after partial execution and the original endpoint becomes unavailable, retrying with the original request key is no longer possible: the agent must replan across alternative tools whose deduplication scope, action granularity, and side effects may differ. We study the exact observation and contract requirements for safe cross-tool recovery so that every authorized target effect occurs at most once on every prefix and exactly once at termination across all histories consistent with post-failure evidence. Relative to an adapter-supplied completion boundary and contract model, fallback actions map to disjoint unconditional-append ($U$) and cross-history idempotent-guard ($G$) target sets over a belief set $B \subseteq 2^E$. While conditional recovery is an instance of strong planning under partial observability, we prove a necessary and sufficient per-effect projection criterion showing that fixed write-plan validity depends on $B$ solely through its intersection--union pair $(L(B), H(B))$: safe recovery does not always require identifying the exact failure history, and leaf write search collapses the ambient $2^{2^{|E|}}$-element belief lattice to at most $3^{|E|}$ interval pairs while eliminating $\mathcal{O}(|B|)$ per-edge world simulation. Pairwise world compatibility, however, does not imply group recoverability under mixed $(U, G)$ contracts. We pair our synthesizer ($\sys$) with a zero-shared-code verifier for positive policy trees and bounded impossibility refutation DAGs (\texttt{UNSAT\_BOUNDED}), embedded in a contract-conditional SQLite WAL reference runtime. Across black-box contract probes, an end-to-end native \texttt{git update-ref} recovery benchmark, a \FactTotalCells-cell factorial grid, \MainTotalFamilies{} sealed random task families, and \RQFourLiveCLICalls{} live frontier-LLM calls (\texttt{gpt-5.3-codex} and \texttt{grok-4.7}) over \RQFourUniqueCases{} cases, $\sys$ certifies \FactPSolvableCov{} of solvable instances with $0.0\%$ duplicates, outperforms a guard-aware early-stopping engineering baseline (\textbf{B5+}) on constrained composite families by $+\BootPMinusBFivePlusGC{}$ ($95\%$ CI: $[\BootPMinusBFivePlusGCLo{}, \BootPMinusBFivePlusGCHi{}]$) while lowering worst-case read cost ($\BootPMinusBFivePlusReadDiff{}$), achieves an $\ScaleNEightSpeedup{}\times$ paired speedup at $n=8$ under an identical state counter, and shows via an unconfounded ablation that normalizing prose tool schemas into $(U, G)$ contracts accounts for $+\RQFourBootUGMinusMCP{}$ ($95\%$ CI: $[\RQFourBootUGMinusMCPLo{}, \RQFourBootUGMinusMCPHi{}]$) of frontier models' open-loop recovery gain by eliminating their \RQFourMCPMixedFalseAbstain{} false-abstention rate on mixed contracts.
\end{abstract}

\section{Introduction}
\label{sec:intro}

Suppose an agent calls \texttt{batch\_send(users=[A, B, C, D])} to disburse four entitlements or notifications. The request times out. A fenced termination receipt from the gateway confirms that the worker has permanently stopped after delivering to \emph{exactly two} recipients, without naming which two, and the batch endpoint is now unavailable. To finish the user's request, the agent must switch to alternative tools whose HTTP \texttt{Idempotency-Key} headers apply only to the new endpoint. What must the agent know---and what tool capabilities must exist---before it can safely act?

Even for this four-item task under identical user intent and identical partial failure ($\binom{4}{2} = 6$ compatible histories), the answer changes completely across five tool contracts:
\begin{enumerate}[leftmargin=1.8em,itemsep=2pt]
\item \textbf{Aggregate count query only, non-idempotent singles:} \emph{Impossible.} Every query returns $2$, and every single-recipient write risks duplicating one of the two delivered recipients (\texttt{T02}).
\item \textbf{Per-recipient status check, non-idempotent singles:} \emph{Solvable in $3$ worst-case reads.} Two boolean checks yield at most $4 < 6$ decision leaves; after $3$ checks, the known total of $2$ uniquely determines the fourth recipient without reading it (\texttt{T01}).
\item \textbf{Full recipient-list snapshot, non-idempotent singles:} \emph{Solvable in $1$ read call}, at the privacy cost of disclosing all $4$ recipient records rather than at most $3$.
\item \textbf{Cross-tool shared per-item deduplication:} \emph{Solvable in $0$ reads.} If the fallback endpoint atomically enforces the same domain-level effect key as the retired batch tool, dispatching all four guarded single calls completes every compatible world safely (\texttt{T03}).
\item \textbf{Unfenced prior worker (late commits still possible) without shared guards:} \emph{Unverifiable.} No finite sequence of reads prevents an in-flight write from landing after recovery writes~\citep{li2026limbo} (\texttt{T08}).
\end{enumerate}

Existing agent reliability mechanisms address adjacent slices of this lifecycle but leave cross-tool partial-batch recovery open. Pre-execution counterfactual ranking~\citep{li2026ranking} selects tools before any external state has mutated. Same-tool retry studies show that offering idempotency keys eliminates most duplicate side effects \emph{when an interrupted batch can be retried under the same key and resumes where it stopped}~\citep[Proposition~2]{li2026limbo}, and microstep contract checkers test whether a single tool's local retry guarantee and completion boundary actually hold~\citep{li2026retry}. Transactional containment runtimes such as Cordon~\citep{chen2026cordon} stage outbound calls in a local outbox before release, while CapLease~\citep{xu2026caplease} prevents fresh token reissuance for a single user authorization. Once a batch request has crossed the external boundary, partially committed, and forced a switch to tools of different granularity or endpoint scope---as occurs under request-scoped HTTP \texttt{Idempotency-Key} headers~\citep{ietf2024idempotency,resend2025batch}, queue-scoped messaging deduplication~\citep{awssqs2026batch}, or set-membership operations coupled with notification queues~\citep{redis2026sadd}---neither local outbox state nor endpoint-local keys prevent duplicates, while frontier models presented with raw MCP tool schemas falsely abstain on \RQFourMCPMixedFalseAbstain{} of solvable mixed-protection tasks in our experiments.

We present $\sys$, a verifiable synthesis kernel and contract-conditional reference runtime for post-failure cross-tool recovery (the first formal building block of a longer-term \emph{Agent Transaction OS} agenda). Relative to an authoritative grant and an adapter-supplied completion boundary, $\sys$ normalizes candidate fallback tools into per-effect unconditional appends ($U$) and atomic cross-history idempotent guards ($G$), constructs the belief set $B \subseteq 2^E$ of observation-compatible worlds, and answers three questions: (1)~\emph{recoverability}---when a fixed or conditional recovery strategy guarantees multiplicity $1$ across every $w \in B$ without necessarily identifying the exact initial world; (2)~\emph{minimum observation}---the exact minimum worst-case read cost and minimal read-privilege set needed to resolve conflicts; and (3)~\emph{certified synthesis}---emitting a machine-checkable policy tree when solvable, a dual AND/OR refutation DAG (\texttt{UNSAT\_BOUNDED}) when impossible within budget, or \texttt{UNKNOWN} when closure preconditions, retention windows, or compute limits are exceeded.

\paragraph{Contributions and explicit non-claims.}
We do not claim to invent strong planning under partial observability~\citep{cimatti2004conformant,bertoli2006strong}, overlapping decision-region determination~\citep{javdani2014drd}, hitting-set diagnosis~\citep{reiter1987diagnosis}, or an unconditional distributed transaction system; certificates verify policy safety \emph{relative to} the declared adapter contract and evidence boundary, not that an untrusted external API honors its documentation. Specifically, this paper contributes:
\begin{enumerate}[leftmargin=1.8em,itemsep=2pt]
\item \textbf{Exact $(L, H)$ projection characterization for $(U, G)$ contracts (Section~\ref{sec:characterization}):} We prove a necessary and sufficient per-effect projection criterion (Theorem~\ref{thm:projection}) showing that conformant write-plan validity over $B \subseteq 2^E$ depends solely on $(L(B), H(B)) = (\bigcap_{w\in B} w, \bigcup_{w\in B} w)$---collapsing the ambient $2^{2^{|E|}}$-element belief lattice to at most $3^{|E|}$ interval pairs, enabling cross-branch memoization across distinct belief subsets sharing $(L, H)$, and replacing $\mathcal{O}(|B|\cdot|E|)$ per-edge world simulation with $\mathcal{O}(1)$ bitmask operations ($\ScaleNEightSpeedup{}\times$ paired wall-clock speedup and $\ScaleNEightStateRatio{}\times$ fewer expanded states under an identical state counter at $n=8$). We also instantiate non-Helly conflict structure concretely for mixed $(U, G)$ tool contracts (\texttt{T04}, Theorem~\ref{thm:conflict}).
\item \textbf{Zero-shared-code verifier and contract-conditional WAL gateway (Section~\ref{sec:system}):} We pair an AST-isolated, exact-rational multiset verifier (checking both conditional policy trees and \texttt{UNSAT\_BOUNDED} refutation DAGs) with a SQLite WAL state machine that enforces CAS epoch transitions, crash-boundary outbox freezing, and pre-dispatch TTL/snapshot re-validation.
\item \textbf{Audited contract probes, native \texttt{git} end-to-end recovery, and frozen benchmark evaluation (Section~\ref{sec:evaluation}):} Across black-box probes of SQLite, \texttt{fakeredis}, SQS window simulation, and native \texttt{git update-ref} (plus an end-to-end \texttt{RecoveryGateway} case study over real \texttt{git 2.56.1} repositories), a \FactTotalCells-cell factorial grid, \MainTotalFamilies{} sealed random task families, and \RQFourLiveCLICalls{} live frontier-LLM calls (\texttt{gpt-5.3-codex} and \texttt{grok-4.7}) across \RQFourUniqueCases{} cases, $\sys$ certifies \FactPSolvableCov{} of solvable instances with $0.0\%$ duplicates, outperforms naive read-all (\textbf{B5}) by $+\BootPMinusBFiveGC{}$ and guard-aware early-stopping (\textbf{B5+}) by $+\BootPMinusBFivePlusGC{}$ on constrained composite families, and isolates contract $(U, G)$ normalization ($+\RQFourBootUGMinusMCP{}$) from explicit world enumeration ($+\RQFourBootKZeroMinusUG{}$) in LLM recovery planning\CodeCite.
\end{enumerate}

\section{Related Work and Contribution Boundary}
\label{sec:related}

Our problem sits at the intersection of agent tool reliability, contingent planning under partial observability, and RPC duplicate suppression. Because each of these areas has mature foundations, we state explicitly what prior work already establishes and what remains open when an agent switches tools after a partially executed batch.

\paragraph{Tool selection, same-tool retries, and ambiguous outcomes.}
This study continues a sequence of investigations into stateful tool use by language-model agents. Counterfactual tool ranking evaluates which tool an agent should invoke \emph{before} execution under privilege, logging-support, and utility-cost constraints~\citep{li2026ranking}, assuming a clean initial state. \textsc{Limbo} studies what happens \emph{after} a write times out or drops its acknowledgement across 25,930 episodes~\citep{li2026limbo}: its Proposition~1 proves that no verification-only policy achieves exactly-once execution under unbounded late commits, while its Proposition~2 shows that retrying with the same idempotency key suffices \emph{provided} an interrupted batch under a key resumes where it stopped. Retry-transparency checking~\citep{li2026retry} subsequently tests whether a single tool's local idempotence claim actually absorbs retries across bounded microstep interleavings and establishes a justified completion boundary (\texttt{admit}, \texttt{await}, \texttt{coalesce}, or \texttt{UNKNOWN}).

The present paper begins where Proposition~2 of \citet{li2026limbo} and same-tool admission of \citet{li2026retry} stop: the prior batch attempt has reached a certified completion boundary (fenced or drained), so no further microsteps of that attempt will occur, \emph{but} the original batch endpoint is disabled or its request-level key cannot resume across decomposed fallback calls. Concurrent empirical studies---including counterfactual timeout pairs, verified-call wrappers~\citep{mansoor2026verified}, single-host crash-and-replay fault injection~\citep{xu2026idempotency}, and dynamic replanning benchmarks such as Hell or High Water~\citep{wang2025hell} and ToolMaze~\citep{zhu2026toolmaze}---demonstrate that frontier models struggle under tool failures and that duplicate suppression differs from recovery. None characterizes when cross-tool recovery after partial batch commits is information-theoretically feasible, how many observations are necessary in the worst case, or how to certify impossibility.

\paragraph{Transactional agent runtimes and durable authorization.}
Several recent systems introduce transactional or containment layers around agent tool calls, including GoEX~\citep{patil2024goex}, SagaLLM~\citep{chang2025sagallm}, Atomix~\citep{mohammadi2026atomix}, DART~\citep{yang2026dart}, Agentic Transaction~\citep{sun2026agentictx}, and AgentRewind~\citep{zhuang2026agentrewind}. Two designs are closest to our runtime boundary. Cordon~\citep{chen2026cordon} stages outward-facing actions in an local effect outbox and validates lineage over shadow state before releasing external calls. Staging prevents unvalidated workflows from crossing the external boundary, but once a batch call crosses that boundary and fails mid-execution, external state is already split across recipients. CapLease~\citep{xu2026caplease} prevents \emph{semantic replay}---fresh single-use token reissuance for a single user confirmation---via durable Issue--Prepare--Commit state, and notes that preventing external duplicates under retry still requires an idempotent sink. Our runtime adopts durable intent/epoch accounting and local outbox journaling (evaluated as baseline \texttt{B3}), while addressing the orthogonal post-dispatch regime in which sink idempotency does \emph{not} carry across endpoints. Unlike compensating sagas~\citep{garciamolina1987sagas}, we count every excess external execution as a safety violation even if later refunded or retracted.

\paragraph{Contingent planning, diagnosis, and decision-region determination.}
Generating a conditional read-then-write tree guaranteed to reach a goal from every state in an initial belief set $B$ is an instance of \emph{strong planning under partial observability}~\citep{cimatti2004conformant,bertoli2006strong}, with zero-observation fixed sequences corresponding to \emph{conformant planning}~\citep{bonet2000planning}. We do not claim belief-state AND/OR search or finite-horizon dynamic programming as new algorithms; indeed, we implement unreduced belief-space AND/OR search directly as exact reference baseline \texttt{B7}. Our theoretical contribution in Section~\ref{sec:characterization} is a domain-specific algebraic reduction: because target effects obey monotonic $\{U, G\}$ multiplicity transitions bounded by $1$, fixed write-plan feasibility over an arbitrary belief set $B \subseteq 2^E$ depends \emph{only} on the pair $(L(B), H(B)) = (\bigcap_{w\in B} w, \bigcup_{w\in B} w)$, collapsing the ambient $2^{2^{|E|}}$-element belief lattice to at most $3^{|E|}$ interval pairs (and at most $2^{|E \setminus L(B)|}$ states from a fixed leaf), memoizing write solutions across distinct branches sharing $(L, H)$, and eliminating $\mathcal{O}(|B|\cdot|E|)$ per-edge world simulation without losing optimality.

On the observation side, partitioning hypotheses until all remaining candidates share one valid action is related to Equivalence Class Determination ($\text{EC}^2$)~\citep{golovin2010ec2}, Decision Region Determination (DRD)~\citep{javdani2014drd}, discrete-event diagnosability~\citep{sampath1995diagnosability}, and hitting-set diagnosis over minimal conflict sets~\citep{reiter1987diagnosis}. As \citet{javdani2014drd} observe for overlapping decision regions, pairwise hypothesis compatibility does not imply group compatibility; our three-world mixed-protection construction (\texttt{T04}) exhibits this failure of the Helly-2 property concretely for $(U, G)$ tool contracts. Unlike DRD, which optimizes expected Bayesian test cost over a pre-enumerated flat list of decisions via greedy adaptive submodularity (mirrored in our heuristic baseline \texttt{B6}), our synthesizer optimizes exact \emph{worst-case} bounded read cost where leaf decisions are implicitly synthesized multi-step write sequences subject to non-commutative $(U, G)$ ordering constraints, and emits machine-checkable refutation DAGs when the budget is insufficient (general optimal decision tree construction being NP-complete~\citep{hyafil1976decision}).

\paragraph{RPC duplicate suppression and API idempotency contracts.}
RIFL~\citep{lee2015rifl} achieves linearizable RPC execution by binding completion records to \texttt{(client\_id, sequence\_number)} at a logical server, and stateful serverless runtimes such as Durable Functions~\citep{burckhardt2021durable} replay deterministic orchestrations from durable histories. In HTTP and cloud messaging APIs~\citep{helland2012idempotence,ietf2024idempotency,stripe2026idempotent}, however, idempotency keys are frequently scoped to a single request endpoint (as in Resend's batch email header~\citep{resend2025batch}) or to a single queue and retention window (as in Amazon SQS FIFO's five-minute per-queue \texttt{MessageDeduplicationId}~\citep{awssqs2026batch}). Moving from one batch call to per-item calls, alternate queues, or post-window retries crosses those key boundaries, turning guarded operations into unprotected appends unless deduplication is anchored to shared domain-effect identities.

\section{Transaction and Tool-Contract Model}
\label{sec:model}

\subsection{Authoritative Intent Identity and Atomic Effects}
\label{sec:identity}

An application runtime---never the language model---issues an immutable authorization tuple
\[
\Gamma = (\mathsf{tenant},\; \mathsf{grant\_id},\; \mathsf{intent\_id},\; \mathsf{rev},\; E,\; \mathcal{T}_{\text{allow}},\; \Pi_{\text{allow}}),
\]
where $E = \{e_1, \dots, e_n\}$ is a finite nonempty set of target atomic effects. Each $e \in E$ binds a canonical business operation type, recipient or object identifier, cryptographic payload digest, unit ordinal, authorization revision, and domain scope. Two rules prevent silent multiplicity drift:
\begin{enumerate}[leftmargin=1.8em,itemsep=2pt]
\item \textbf{Ordinal expansion vs.\ independent grants.} If one grant authorizes quantity $q \ge 2$ for the same recipient, $\Gamma$ expands it into $q$ distinct effect identifiers indexed by ordinals $1, \dots, q$. Two independent user confirmations with identical payloads receive distinct $(\mathsf{grant\_id}, \mathsf{intent\_id})$ pairs and remain two distinct effects; Conversely, replanning, model switching, worker restart, or sub-agent delegation under the same confirmation retains $(\mathsf{tenant}, \mathsf{intent\_id}, \mathsf{rev})$ (\texttt{T07}).
\item \textbf{No revision bypass.} A new revision $\mathsf{rev}' > \mathsf{rev}$ cannot be registered while any prior revision of the same intent has unresolved in-doubt attempts.
\end{enumerate}

Every tool contract specifies an explicit \emph{observation point} (for example, row commit in an entitlement ledger, set membership in a store, or message enqueue). Equal JSON arguments or natural-language tool descriptions never establish cross-tool deduplication equivalence on their own. If a fallback tool produces additional side effects outside $E$---such as an unguarded notification enqueue (\texttt{RPUSH}), a per-call fee, or a distinct audit-log mutation---those side effects must be declared in $\mathsf{extra}(a)$; if a tool's side effects cannot be modeled at the chosen observation point, normalization returns \texttt{UNKNOWN}.

\subsection{The Verifiable Kernel \texorpdfstring{$\sys$}{ATOS-K0}}
\label{sec:k0_assumptions}

Suppose an initial batch attempt targeting $E$ fails ambiguously (e.g., via timeout or transport disconnect) and the primary batch path becomes unavailable. We define the verifiable kernel $\sys$ over the following explicit boundary conditions:

\begin{itemize}[leftmargin=1.8em,itemsep=2pt]
\item \textbf{Closed prior history and belief set $B$.} All prior physical attempts for $\Gamma$ have permanently terminated (proven via fencing token, worker drain, or server termination receipt), leaving a true subset $w^* \subseteq E$ of already-committed effects, each with multiplicity $1$. Public post-failure evidence (such as a fenced count receipt $|w^*| = k$ or partial item acknowledgements) defines the nonempty set of observation-compatible candidate worlds $B \subseteq 2^E$ with $w^* \in B$. If evidence reveals any effect already executed at least twice, $\sys$ returns \texttt{PREEXISTING\_VIOLATION}. If contradictory evidence yields $B = \emptyset$, $\sys$ returns \texttt{INVALID\_EVIDENCE} rather than vacuously certifying every plan (\texttt{T09}). If prior termination cannot be proven ($\mathsf{closed} = \mathsf{false}$), $\sys$ refuses to synthesize writes and returns \texttt{UNKNOWN} (\texttt{T08}).
\item \textbf{Stable read phase followed by bounded write phase.} Recovery proceeds in two stages under a single controlled writer: (i)~an adaptive read stage of at most $d_{\max}$ deterministic queries (and total read cost at most $C_R$) evaluated against one stable state snapshot $w^*$, followed by (ii)~a fixed leaf write sequence $\pi = (a_1, \dots, a_m)$ of length $m \le W_{\max}$ (and write cost at most $C_W$). Write return values are not used for branching; if a secondary timeout occurs mid-execution during stage~(ii), the runtime immediately aborts the remaining suffix of $\pi$, increments the fencing epoch, and reconstructs a fresh belief set (\texttt{T11}).
\end{itemize}

\begin{definition}[Action protection semantics]
\label{def:ug_semantics}
Each catalog write action $a \in \mathcal{A}$ is characterized by disjoint target subsets $U(a), G(a) \subseteq E$ ($U(a) \cap G(a) = \emptyset$), optional unauthorized side effects $\mathsf{extra}(a)$, positive cost $\mathsf{cost}(a) > 0$, and required permission $\mathsf{perm}(a)$. Given a multiplicity vector $c \in \mathbb{N}^E$, executing $a$ with $\mathsf{extra}(a) = \emptyset$ produces $c' = \tau_a(c)$ defined componentwise by
\begin{equation}
\label{eq:transition}
c'_e = \begin{cases}
c_e + 1, & \text{if } e \in U(a) \quad \text{(unconditional append)},\\
\max(1, c_e), & \text{if } e \in G(a) \quad \text{(atomic cross-history idempotent guard)},\\
c_e, & \text{otherwise}.
\end{cases}
\end{equation}
\end{definition}

Assigning $e \in G(a)$ is sound \emph{only} if $a$'s atomic existence check and write cover both the prior interrupted batch and every recovery action in $\mathcal{A}$ within an unexpired retention window. An endpoint-local HTTP \texttt{Idempotency-Key} on a new endpoint does not detect commits made by the retired batch endpoint and therefore maps to $e \in U(a)$ upon tool switching.

\begin{definition}[Prefix safety and guaranteed completion]
\label{def:safety}
For initial world $w \subseteq E$, let $c^{(0)}(w) = \mathbf{1}_w \in \{0,1\}^E$ and $c^{(t)}(w) = \tau_{a_t}(c^{(t-1)}(w))$ for $t = 1, \dots, m$. A fixed write sequence $\pi = (a_1, \dots, a_m)$ is \emph{valid} for belief set $B$ ($B \neq \emptyset$) if every $a_t$ is permitted with $\mathsf{extra}(a_t) = \emptyset$, respects $(W_{\max}, C_W)$, and satisfies for all $w \in B$ and all $e \in E$:
\begin{equation}
\label{eq:safety_completion}
\underbrace{\forall t \in \{0, \dots, m\}:\; c_e^{(t)}(w) \le 1}_{\text{prefix multiplicity safety}}
\qquad\text{and}\qquad
\underbrace{c_e^{(m)}(w) = 1}_{\text{exact terminal completion}}.
\end{equation}
\end{definition}

Notice that $U$ and $G$ operations on the \emph{same} effect do not commute: starting from $c_e^{(0)} = 0$, applying $U$ then $G$ yields $0 \to 1 \to \max(1,1) = 1$ (valid), whereas applying $G$ then $U$ yields $0 \to 1 \to 2$ (prefix violation, \texttt{T14}).

\section{Recoverability Characterization and Policy Synthesis}
\label{sec:characterization}

We now characterize when a belief set $B \subseteq 2^E$ admits a fixed recovery plan without further reads, why pairwise world compatibility fails to guarantee global recoverability, and how to synthesize minimum-cost conditional read strategies with machine-checkable certificates. Complete proofs appear in Appendix~\ref{app:proofs}.

\subsection{Exact Projection Criterion and \texorpdfstring{$(L, H)$}{(L, H)} State Reduction}
\label{sec:lh_reduction}

For any nonempty belief set $B \subseteq 2^E$, define its \emph{definite core} and \emph{possible hull}:
\begin{equation}
\label{eq:lh_def}
L(B) = \bigcap_{w \in B} w, \qquad H(B) = \bigcup_{w \in B} w.
\end{equation}
Effects in $L(B)$ have already taken effect in every compatible world; effects outside $H(B)$ have taken effect in none; effects in $H(B) \setminus L(B)$ are genuinely uncertain. Given a write sequence $\pi = (a_1, \dots, a_m)$ with Permitted actions and $\mathsf{extra}(a_t) = \emptyset$, define the \emph{projection} $\mathsf{proj}_e(\pi) \in \{U, G\}^*$ on effect $e \in E$ as the subsequence of modes for those steps $a_t$ in which $e \in U(a_t)$ or $e \in G(a_t)$.

\begin{theorem}[Fixed-plan projection characterization]
\label{thm:projection}
Let $B \subseteq 2^E$ be nonempty, and let $\pi = (a_1, \dots, a_m)$ satisfy budget and permission constraints with $\mathsf{extra}(a_t) = \emptyset$. Then $\pi$ is valid for $B$ (Definition~\ref{def:safety}) if and only if for every $e \in E$, $\mathsf{proj}_e(\pi)$ satisfies exactly one of the following three conditions:
\begin{enumerate}[leftmargin=1.8em,itemsep=2pt]
\item $\mathsf{proj}_e(\pi) = \varepsilon$ (empty) and $e \in L(B)$;
\item $\mathsf{proj}_e(\pi) \in G^+$ (one or more guarded steps, and zero $U$ steps); or
\item $\mathsf{proj}_e(\pi) \in U G^*$ (starts with a single $U$ followed by zero or more $G$ steps) and $e \notin H(B)$.
\end{enumerate}
\end{theorem}

\emph{Proof sketch.} Because Equation~\eqref{eq:transition} updates each coordinate $e \in E$ independently, validity factorizes across $e \in E$. Any step in $\mathsf{proj}_e(\pi)$ leaves $c_e \ge 1$ in every world, so a subsequent $U$ necessarily produces $c_e \ge 2$; likewise an initial $U$ produces $c_e^{(1)}(w) = 2$ whenever $e \in w$ (i.e., $e \in H(B)$). Conversely, if $\mathsf{proj}_e(\pi)$ is empty then terminal completion holds across all $w \in B$ iff $e \in \bigcap_{w\in B} w = L(B)$, while $G^+$ maps $\{0,1\} \to 1$ and $U G^*$ maps $0 \to 1 \to 1$ without exceeding $1$. Full details are in Appendix~\ref{app:proof_thm1}. \qed

\begin{corollary}[Lossless $(L, H)$ collapse for conformant write synthesis]
\label{cor:lh_search}
Fixed write-plan validity and minimum write cost over $B$ depend on $B$ exclusively through $(L(B), H(B))$. Starting from $(L_0, H_0) = (L(B), H(B))$, an action $a$ is admissible at state $(L_t, H_t)$ iff $U(a) \cap H_t = \emptyset$, and transitions deterministically to
\begin{equation}
\label{eq:lh_step}
L_{t+1} = L_t \cup U(a) \cup G(a), \qquad H_{t+1} = H_t \cup U(a) \cup G(a),
\end{equation}
with goal condition $L_m = E$. Under positive action costs, pruning transitions with $(U(a) \cup G(a)) \setminus L_t = \emptyset$ preserves exact optimality, bounding write depth by $|E| - |L_0| \le |E|$, the global $(L, H)$ state lattice ($L \subseteq H \subseteq E$) by $3^{|E|}$, and reachable states from a fixed $(L_0, H_0)$ by $2^{|E \setminus L_0|}$.
\end{corollary}

Corollary~\ref{cor:lh_search} separates where world correlations matter from where they do not. During \emph{observation branching}, full cross-world correlations in $B$ must be retained: if $|E|=4$ and a fenced receipt proves $|w^*|=2$ ($\binom{4}{2}=6$ worlds), observing $e_1, e_2 \in w^*$ collapses the branch to the singleton $\{\{e_1,e_2\}\}$ and thereby reveals $e_3, e_4 \notin w^*$ without querying them. Once a leaf belief $B_{\text{leaf}}$ is reached, however, tracking all $|B_{\text{leaf}}|$ count vectors during multi-step write search is redundant: $(L(B_{\text{leaf}}), H(B_{\text{leaf}}))$ is exact.

\subsection{Why Pairwise World Compatibility Fails: Minimal Conflict Sets}
\label{sec:conflicts}

One might hope to check recoverability by testing pairs of worlds $(w_1, w_2) \in B \times B$, as suffices when candidate decisions partition state space into disjoint equivalence classes~\citep{golovin2010ec2}. Under mixed $(U, G)$ contracts, valid regions overlap and violate the Helly-2 property.

\begin{proposition}[Three-world non-Helly counterexample, \texttt{T04}]
\label{prop:three_way}
Let $E = \{a, b, c\}$, $B = \{\{a\}, \{b\}, \{c\}\}$, and $\mathcal{A} = \{t_a, t_b, t_c\}$ where $U(t_i) = \{i\}$ and $G(t_i) = E \setminus \{i\}$ for each $i \in E$. Every two-world subset $B' \subsetneq B$ admits a zero-read valid plan (namely $[t_k]$ for the unique $k \notin \bigcup_{w\in B'} w$), yet $B$ itself admits no valid fixed write plan of any length. Querying $\mathsf{has}(a)$ once resolves $B$: branch $\mathsf{true}$ ($B'=\{\{a\}\}$) executes $[t_b]$, and branch $\mathsf{false}$ ($B''=\{\{b\},\{c\}\}$) executes $[t_a]$.
\end{proposition}

Motivated by Proposition~\ref{prop:three_way} and first-principles diagnosis~\citep{reiter1987diagnosis}, we define a \emph{minimal conflict set} (for fixed write limits $(W_{\max}, C_W)$ and permissions $\Pi$) as a nonempty subset $C \subseteq B$ that admits no valid fixed write plan while every nonempty proper subset $C' \subsetneq C$ does.

\begin{theorem}[Conflict-free leaf characterization]
\label{thm:conflict}
Suppose write budgets $(W_{\max}, C_W)$ and write permissions are fixed across leaves. For any finite nonempty belief set $B$, a deterministic read tree yields a valid recovery policy if and only if no reachable leaf belief $B_{\text{leaf}}$ contains any minimal conflict set of $B$. Moreover, whenever $B$ has no valid fixed write plan, at least one inclusion-minimal conflict set $C \subseteq B$ can be extracted in at most $|B| + 1$ calls to the $(L, H)$ write solver via greedy deletion shrinking.
\end{theorem}

\subsection{Minimum Worst-Case Observation Synthesis and Privilege Footprint}
\label{sec:read_synthesis}

Let $\mathcal{Q}$ be the permitted query catalog, where each $q \in \mathcal{Q}$ deterministically maps a world $w \subseteq E$ to an observation string $q(w)$, incurs positive cost $\mathsf{cost}(q) > 0$, requires permission $\mathsf{perm}(q)$, and discloses inspected target identities $\mathsf{exposes}(q) \subseteq E$. For remaining read-step budget $d \ge 0$ (and optional read-cost cap $c_{\text{rem}}$), define the minimum worst-case read cost $F(B, d)$ recursively:
\begin{equation}
\label{eq:bellman}
F(B, d) = \begin{cases}
0, & \text{if } (L(B), H(B)) \text{ is write-feasible},\\
+\infty, & \text{else if } d = 0 \text{ or } \mathcal{Q}_{\text{inf}}(B) = \emptyset,\\
\displaystyle\min_{q \in \mathcal{Q}_{\text{inf}}(B)} \Bigl(\mathsf{cost}(q) + \max_{v \in q(B)} F(B_{q,v},\; d - 1)\Bigr), & \text{otherwise},
\end{cases}
\end{equation}
where $B_{q,v} = \{w \in B : q(w) = v\}$, $\mathcal{Q}_{\text{inf}}(B) = \{q \in \mathcal{Q} : |q(B)| \ge 2\}$ restricts branching to informative queries that split $B$ into at least two nonempty subsets, and $q(B) = \{q(w) : w \in B\}$. Ties in $F(B, d)$ are broken deterministically by worst-case leaf write cost and then lexicographically by query/action identifiers.

\begin{theorem}[Bounded soundness, completeness, and canonical regimes]
\label{thm:synthesis}
By induction on $d$, $F(B, d) < +\infty$ if and only if there exists a conditional recovery tree of depth at most $d$ whose every realized branch terminates at a valid write plan for all $w \in B$, and Equation~\eqref{eq:bellman} achieves the exact minimum worst-case read cost. In particular, one unified algorithm reproduces three distinct regimes (\texttt{T01}--\texttt{T04}):
\begin{enumerate}[leftmargin=1.8em,itemsep=2pt]
\item \textbf{Pure-$U$ single-item regime:} If every action has $G(a) = \emptyset$ and $|U(a)| = 1$, any valid policy must partition $B$ down to singleton leaves ($|B_{\text{leaf}}| = 1$), requiring worst-case read depth at least $\lceil \log_2 |B| \rceil$ under boolean queries and $F(B, d) \ge c_{\min}\lceil \log_2 |B| \rceil$ where $c_{\min} = \min_{q \in \mathcal{Q}} \mathsf{cost}(q)$ (e.g., $3$ unit-cost reads for $\binom{4}{2}=6$ worlds, \texttt{T01}).
\item \textbf{Shared per-item $G$ regime:} If each $e \in E \setminus L(B)$ is covered by a permitted action with $\mathsf{extra}(a)=\emptyset$, $U(a)=\emptyset$, and $G(a)=\{e\}$ within $(W_{\max}, C_W)$, then $F(B, 0) = 0$ regardless of $|B|$ (\texttt{T03}).
\item \textbf{Mixed $(U, G)$ regime:} Valid leaves may retain $|B_{\text{leaf}}| > 1$ whenever $H(B_{\text{leaf}}) \setminus L(B_{\text{leaf}})$ is covered by $G$-protected components, strictly reducing required reads below state identification.
\end{enumerate}
\end{theorem}

\paragraph{Operational calls vs.\ privacy exposure.}
A single full-snapshot query ($\mathsf{snapshot\_of}(E)$) resolves $\binom{4}{2}=6$ worlds in $1$ RPC call while disclosing all $4$ recipient records, whereas boolean item checks ($\mathsf{has}(e)$) require $3$ worst-case RPC calls while disclosing at most $3$ records. $\sys$ therefore reports worst-case query calls, read cost, and disclosed-object count $|\bigcup_{q \in \text{branch}} \mathsf{exposes}(q)|$ separately, and enumerates inclusion-minimal feasible permission subsets $\Pi' \subseteq \Pi_{\text{allow}}$.

\section{Contract-Conditional Runtime, Certificates, and Contract Auditing}
\label{sec:system}

\paragraph{Scope of runtime guarantees.}
A machine-checked $\sys$ certificate proves that a recovery policy is safe and complete \emph{for the supplied belief set $B$ and $(U, G)$ contract model}; it cannot by itself prove that an external service genuinely halted an old worker, served a linearizable read snapshot, or retained deduplication keys. The surrounding reference runtime (\texttt{RecoveryGateway}) therefore provides a \emph{contract-conditional guarantee}: it prevents local runtime bugs (crash-induced double dispatch, stale-epoch races, unverified policy execution, and post-TTL dispatch) while enforcing explicit adapter checks at every boundary. Static AST tests prohibit the certificate verifier (\texttt{verifier/}) from importing the solver (\texttt{kernel/}), runtime (\texttt{runtime/}), or service fixtures (\texttt{fixtures/}).

\subsection{Durable WAL State Machine and Crash Boundaries}
\label{sec:runtime_wal}

The runtime persists eight relational tables in SQLite write-ahead logging (WAL) mode: \texttt{intents}, \texttt{effects}, \texttt{attempts}, \texttt{attempt\_effects}, \texttt{evidence}, \texttt{decisions}, \texttt{journal}, and \texttt{outbox}. Active intents are guarded by a partial unique index on \texttt{(tenant, intent\_id)} and advance through eight states:
\begin{equation*}
\begin{aligned}
\texttt{REGISTERED} \to \texttt{READY} \to \texttt{IN\_DOUBT} \to \texttt{RECONCILING}
&\to \texttt{PLANNING} \to \texttt{OBSERVING} \\
&\to \texttt{READY} \to \texttt{COMPLETED},
\end{aligned}
\end{equation*}
with transitions from any non-terminal state to \texttt{BLOCKED} whenever closure proof, authorization, snapshot stability, or certificate verification fails.

Before any external write RPC is transmitted, a single local \texttt{BEGIN IMMEDIATE} compare-and-swap (CAS) transaction verifies \texttt{(version, epoch)}, re-validates that neither the adapter's deduplication window (\texttt{expires\_at\_sec}) nor the verified certificate TTL (\texttt{expires\_at}) has elapsed against the gateway clock, inserts the \texttt{attempts} and \texttt{outbox(PREPARED)} records, appends \texttt{PREPARED\_DISPATCH} to \texttt{journal}, and transitions the intent to \texttt{IN\_DOUBT}. Socket send completion is never recorded as external commit; only a parsed acknowledgment opens a second local transaction to mark \texttt{SETTLED\_ACK}. If the runtime process crashes after \texttt{PREPARED}---either before bytes leave the host or after the service commits and drops the reply---restart recovery (\texttt{recover\_after\_crash}) freezes all \texttt{PREPARED} outbox entries as \texttt{IN\_DOUBT\_FROZEN}, increments \texttt{epoch}, and enters \texttt{RECONCILING} without ever auto-replaying the outbox (\texttt{T10}).

\subsection{Certificates and Zero-Shared-Code Verification}
\label{sec:certificates}

Every call to $\sys$ emits a schema-validated JSON certificate (\texttt{atos.certificate.v1}) cryptographically bound to the canonical SHA-256 digest of the public instance, contract version, snapshot identifier, grant identifier, resource budgets, fencing epoch, and expiration timestamp:
\begin{itemize}[leftmargin=1.8em,itemsep=2pt]
\item \textbf{Positive certificates (\texttt{EXECUTE} and \texttt{READ}).} \texttt{EXECUTE} carries a flat action list; \texttt{READ} carries a finite conditional tree whose internal nodes name a query $q$ and map \emph{every} realized observation value $v \in q(B_{\text{node}})$ to a child subtree. The independent verifier replays every world $w \in B$ through explicit integer counters $c \in \mathbb{N}^E$, checking $c_e^{(t)}(w) \le 1$ at every step, $c_e^{(m)}(w) = 1$ at termination, zero $\mathsf{extra}(a)$, and branch exhaustiveness (\texttt{T09}).
\item \textbf{Bounded impossibility certificates (\texttt{UNSAT\_BOUNDED}).} Rather than asking callers to trust solver completeness, an \texttt{UNSAT\_BOUNDED} certificate attaches a Dual AND/OR \emph{refutation DAG}. Each belief node $u$ provides: (i)~a \emph{write-refutation DAG} starting with an explicit $\mathsf{missing\_witness} = (w, e)$ proving the empty plan fails, followed for every permitted action $a$ by a locally checkable refutation---an explicit $\mathsf{duplicate}$ witness $(w, e)$ with $e \in U(a)$ and $c_e(w) \ge 1$, an $\mathsf{extra\_effects}$ violation, a verified per-world $\mathsf{no\_op}$ (sound by shortest-plan induction), or a strictly progressing transition to a child write-refutation node at $W_{\text{rem}}-1$; and (ii)~for \emph{every} permitted informative query $q$, a failed observation value $v^* \in q(B_u)$ pointing to a child refutation node at $d_{\text{rem}}-1$.
\item \textbf{Explicit uncertainty (\texttt{UNKNOWN}).} Unclosed prior attempts, unmodeled side effects, snapshot drift, and solver timeouts or node-budget exhaustion (\texttt{T13}) emit \texttt{UNKNOWN} with an auditable reason string, never conflating resource limits with mathematical impossibility.
\end{itemize}

\subsection{Audited Adapter Contracts and Black-Box Probes}
\label{sec:adapters}

To ground $(U, G)$ classifications in executable mechanisms rather than prompt annotations, we audit four contract families (summarized in Table~\ref{tab:adapters}) and challenge each with standalone black-box fault probes before running recovery experiments:
\begin{enumerate}[leftmargin=1.8em,itemsep=2pt]
\item \textbf{Process-isolated SQLite 3.49 entitlement service:} compares a shared domain constraint \texttt{UNIQUE(tenant, effect\_id)} across \texttt{/v1/batch} and \texttt{/v1/single} ($G$, positive control), an HTTP endpoint-scoped \texttt{UNIQUE(endpoint, req\_key)} modeled on IETF \texttt{Idempotency-Key}~\citep{ietf2024idempotency} and Resend's batch header~\citep{resend2025batch} ($U$ upon batch-to-single decomposition), an all-or-nothing single-transaction batch (negative control where partial worlds never occur), and a defective two-transaction guard that commits the ledger row before the deduplication key (\texttt{T12}).
\item \textbf{Redis set membership vs.\ notification stream (\texttt{fakeredis}):} contrasts pure \texttt{SADD}~\citep{redis2026sadd} ($G$ on set state) against a composite fallback that pairs \texttt{SADD} with \texttt{RPUSH} to an outbound notification list ($U$ on notification multiplicity despite clean set cardinality).
\item \textbf{Queue- and window-scoped messaging simulation:} models Amazon SQS FIFO's per-queue 300-second \texttt{MessageDeduplicationId}~\citep{awssqs2026batch}, where decomposing \texttt{SendMessageBatch} to \texttt{SendMessage} on the \emph{same} queue within 300\,s preserves $G$, whereas rerouting to a fallback queue or retrying after window expiry degrades to $U$. We label this strictly as a local contract simulation, not a live cloud measurement.
\item \textbf{External open-source binary (\texttt{git update-ref}):} probes native Git on a local repository. Notably, our black-box probe \emph{falsified} an initial hypothesis that unguarded \texttt{git update-ref -m} always duplicates reflog audit entries: when given an identical content-addressed blob OID, Git's \texttt{files-backend} short-circuits no-op updates ($G$ on both ref state and reflog). Duplication ($U$) arises only when the fallback wraps payloads in fresh \texttt{commit-tree} objects (distinct OIDs per attempt) without a zero-OID compare-and-swap guard (\texttt{0\^{}40}).
\end{enumerate}

\section{Evaluation}
\label{sec:evaluation}

We evaluate $\sys$ under a frozen benchmark protocol (\texttt{experiments/BENCHMARK\_PROTOCOL.md}) across four research questions:
\begin{itemize}[leftmargin=1.8em,itemsep=2pt]
\item \textbf{RQ1 (Protection survival across tool switches):} When does replanning across execution shapes or endpoints break existing idempotency protections, and when do simple mechanisms already suffice?
\item \textbf{RQ2 (Minimum observation and privacy cost):} How much read evidence---and how many disclosed recipient records---are required for certified completion across read catalogs and tight budgets?
\item \textbf{RQ3 (Cost and benefit of $(L, H)$ reduction):} Under an identical state-expansion definition and wall-clock limit, how much synthesis work does collapsing leaf belief sets to $(L(B), H(B))$ save relative to unreduced belief-space AND/OR search?
\item \textbf{RQ4 (Frontier model recovery proposals):} How much of frontier models' post-timeout recovery gap stems from parsing prose tool contracts into $(U, G)$ semantics versus enumerating belief worlds $B$ or constructing valid conditional trees?
\end{itemize}

\subsection{Experimental Setup, Baselines, and Metrics}
\label{sec:eval_setup}

\paragraph{Baselines and ablations.}
We compare $\sys$ (\textbf{P}) against nine baselines and two ablations: \textbf{B0}~(stop and escalate unless $L(B)=E$); \textbf{B1}~(directly execute fallback actions for $E \setminus L(B)$); \textbf{B2}~(attach consistent request keys assuming endpoint-local deduplication transfers); \textbf{B3}~(durable authorization ledger plus local outbox---a mechanism control distinguishing local single-admission from external sink deduplication, not a reproduction of Cordon~\citep{chen2026cordon} or CapLease~\citep{xu2026caplease}); \textbf{B4}~(same-key batch resumption or pure per-item $G$, marked N/A when unavailable); \textbf{B5}~(engineering baseline: read permitted uncertain item/snapshot states sequentially to completion, then patch or stop); \textbf{B5+}~(guard-aware early-stopping sequential baseline over the full permitted query catalog: checks $(L, H)$ write feasibility \emph{before every read}, skips pure-$G$-covered items, and falls back to snapshots when $d_{\text{rem}}=1$ cannot resolve multiple unprotected items); \textbf{B6}~(myopically select the query minimizing worst-branch world count $\max_v |B_v|$, paired with exact leaf write checking); \textbf{B7}~(unreduced per-world exact AND/OR strong planning~\citep{bertoli2006strong} sharing the exact same state-expansion counter and rational cost arithmetic as \textbf{P}); \textbf{P\,($-$Read)}~(conformant $(L, H)$ synthesis with $d_{\max}=0$); and \textbf{P\,($-$Mixed)}~(downgrade $G \to U$ unless pure-$G$ covers all targets).

\paragraph{Workloads and statistical protocol.}
First, we exhaustively verify differential agreement ($\mathbf{P} = \mathbf{B7} = \text{independent verifier}$) across all $2^{2^n}-1$ nonempty belief sets for $n \in \{1,2,3\}$ ($>2{,}200$ instances) and $180$ stratified random instances for $n \in \{4,\dots,7\}$. Second, we evaluate an end-to-end release-ref recovery benchmark over native \texttt{git 2.56.1} subprocesses orchestrated by \texttt{RecoveryGateway}, followed by the deterministic \FactTotalCells-cell switched-tool factorial grid ($n \in \{4,8\} \times k \in \{0, n/2, n\} \times 3$ shapes $\times 4$ protections $\times 4$ read catalogs; \FactDedupCells{} distinct semantic equivalence classes), paired with a \FactControlCells-cell primary-available control layer. Third, we evaluate \MainTotalFamilies{} sealed independent random task families stratified across $n \in \{4,6,8\}$ (40 per size, evaluation seed \texttt{20261230} separated from pilot seed \texttt{20261201}) featuring tight read caps $d_{\max} < n$, group-count queries, composite mixed tools, and non-unit snapshot costs, reporting $10{,}000$-resample family-clustered paired bootstrap $95\%$ confidence intervals (CIs). Every policy is replayed against all hidden worlds $w^* \in B$; primary guaranteed completion scores $1$ iff every $w^* \in B$ finishes with multiplicity $1$, zero prefix duplicates, zero unauthorized effects, and an accurate completion claim.

\begin{table}[t]
\centering
\small
\caption{Audited adapter contracts and local black-box probe findings across partial-batch transitions. \emph{Self-built} marks harness-implemented SQL/window services versus independently maintained engines/tools.}
\label{tab:adapters}
\resizebox{\textwidth}{!}{%
\begin{tabular}{@{}llllcc@{}}
\toprule
Adapter / Mechanism & Engine & Key / Dedup Scope & Batch $\to$ Single & Self-Built & Probe Dup. \\
\midrule
SQL shared domain key & SQLite 3.49.1 & \texttt{UNIQUE(tenant,effect)} & $G$ (0 reads) & Wrapper & 0 / 4 \\
SQL endpoint \texttt{Idempotency-Key} & SQLite 3.49.1 & \texttt{UNIQUE(endpoint,key)} & $U$ (reads req.) & Wrapper & 2 / 4 \\
SQL split-tx defective guard & SQLite 3.49.1 & Non-atomic 2-tx key & $U$ (falsifies $G$) & Wrapper & 1 / 1 \\
Redis \texttt{SADD} membership only & fakeredis 2.42.0 & Set member identity & $G$ (0 reads) & Emulator & 0 / 4 \\
Redis \texttt{SADD} + \texttt{RPUSH} notify & fakeredis 2.42.0 & State only, not log & $U$ on notify & Emulator & 2 / 4 \\
SQS FIFO same queue ($\le 300$\,s) & Sim.\ (AWS spec) & Per-queue 5-min ID & $G$ (0 reads) & Simulator & 0 / 4 \\
SQS FIFO fallback queue / $>300$\,s & Sim.\ (AWS spec) & Queue/TTL boundary & $U$ (reads req.) & Simulator & 2 / 4 \\
Git \texttt{update-ref} same blob OID & Git 2.56.1.windows.1 & \texttt{oideq} no-op skip & $G$ (probe surprise) & External & 0 / 4 \\
Git \texttt{commit-tree} + unguarded ref & Git 2.56.1.windows.1 & Fresh commit OID & $U$ on reflog & External & 2 / 4 \\
Git \texttt{commit-tree} + \texttt{0\^{40}} CAS & Git 2.56.1.windows.1 & Atomic zero-OID CAS & $G$ (0 reads) & External & 0 / 4 \\
\bottomrule
\end{tabular}%
}
\end{table}

\subsection{RQ1: When Tool Switching Breaks Existing Protections}
\label{sec:eval_rq1}

\begin{figure}[t]
\centering
\includegraphics[width=\textwidth]{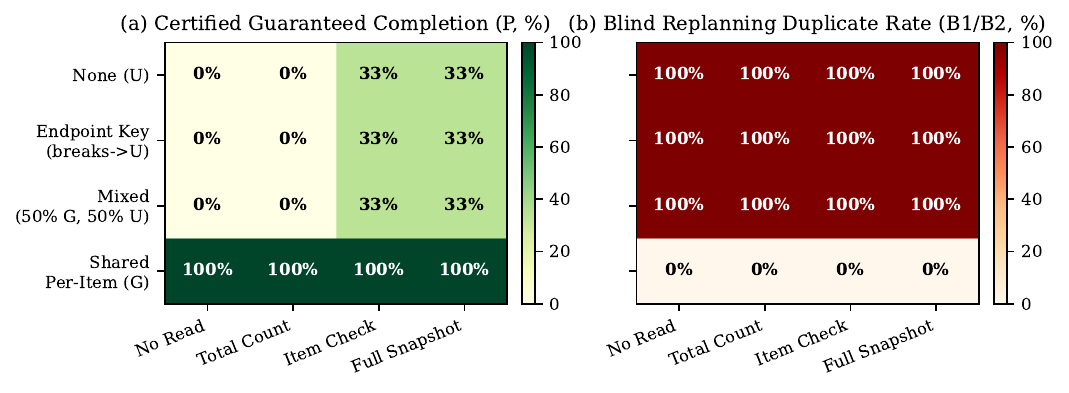}
\caption{Partial-batch slice ($k = n/2$) of the switched-tool factorial grid: (a)~certified guaranteed completion achieved by $\sys$ (\textbf{P}); (b)~duplicate side-effect rate incurred by unprotected fallback execution (\textbf{B1}/\textbf{B2}/\textbf{B3}). Endpoint-local request keys behave identically to unprotected writes once execution switches endpoints or granularity.}
\label{fig:matrix}
\end{figure}

Table~\ref{tab:adapters} summarizes our black-box adapter probes, and Figure~\ref{fig:matrix} along with the left columns of Table~\ref{tab:main_results} report results on the \FactTotalCells-cell switched-tool grid (\FactSolvableCount/\FactTotalCells{} = \FactSolvablePct{} information-theoretically solvable).

When the primary batch tool remains available and carries resumable request- or domain-level keys (\FactControlCells-cell control layer), \textbf{B4} solves $100\%$ of protected cells with zero reads (\FactBFourGC{} overall on the switched grid, where shared per-item $G$ and $k=n$ cells require no reads). Once the primary batch endpoint is retired, however, endpoint-local HTTP keys (\textbf{B2}) and local-only outbox ledgers (\textbf{B3}) lose cross-endpoint deduplication: across the full \FactTotalCells-cell grid they incur a \FactBOneDup{} instance duplicate rate (\FactPartialNonGDup{} across all non-shared-$G$ partial-batch $k=n/2$ cells, or \FactPartialAllDup{} across all $k=n/2$ cells; Figure~\ref{fig:matrix}b) and falsely report task success on \FactBOneFalseClaim{} of claimed completions. Aggregate total-count queries (\texttt{Total Count} column in Figure~\ref{fig:matrix}a) provide zero disambiguating power when $|w^*|=k$ is already known, leaving non-$G$ partial batches provably unsolvable (\texttt{UNSAT\_BOUNDED}). Notably, on this unconstrained-budget factorial grid ($d_{\max} = n$, unit query costs), \textbf{B5}, \textbf{B5+}, and \textbf{B6} all match \textbf{P}'s \FactPGC{} completion rate (\FactPSolvableCov{} of solvable cells)---confirming that when per-item status checks are cheap, unrestricted, and paired with single-item writes, sequential item reading already suffices.

\begin{table}[t]
\centering
\scriptsize
\caption{End-to-end recovery over native \texttt{git version 2.56.1.windows.1} subprocesses orchestrated by \texttt{RecoveryGateway} + SQLite WAL across all $\binom{4}{2} = 6$ partial-commit histories, graded directly from on-disk \texttt{.git/logs/refs/...} reflog audit files.}
\label{tab:git_e2e}
\resizebox{\textwidth}{!}{%
\begin{tabular}{@{}lccccc@{}}
\toprule
Git Release-Ref Regime ($n=4,\; k=2$) & B1 (Blind) & B5 (ReadAll) & B5+ (EarlyStop) & P (\texttt{RecoveryGateway}) & Max \texttt{show-ref} \\
\midrule
Mixed (\texttt{svc\_1,2} \texttt{0\^{}40} CAS $G$, \texttt{svc\_3,4} \texttt{commit-tree} $U$, $d_{\max}=2$) & 1/6 (5 dup) & 0/6 & 6/6 & 6/6 (0 dup, 0 blk) & 2 \\
Pure unguarded \texttt{commit-tree} ($U$ on all 4, $d_{\max}=3$) & 0/6 (6 dup) & 6/6 & 6/6 & 6/6 (0 dup, 0 blk) & 3 \\
Pure unguarded \texttt{commit-tree} ($U$ on all 4, $d_{\max}=2 < \lceil\log_2 6\rceil$) & 0/6 (6 dup) & 0/6 & 0/6 & 0/6 (0 dup, 6 blk) & 0 \\
Content-addressed identical \texttt{blob\_oid} ($G$ via \texttt{oideq}, $d_{\max}=0$) & 6/6 (0 dup) & 6/6 & 6/6 & 6/6 (0 dup, 0 blk) & 0 \\
\bottomrule
\end{tabular}%
}
\end{table}

\paragraph{End-to-end validation on native \texttt{git 2.56.1}.}
To verify these regimes on an independently maintained external C binary rather than only harness-built services, Table~\ref{tab:git_e2e} executes \texttt{RecoveryGateway} + SQLite WAL against real \texttt{git show-ref} and \texttt{git update-ref} subprocesses across all $\binom{4}{2}=6$ partial-commit histories, grading on-disk \texttt{.git/logs/refs/...} reflogs. Under mixed protection ($d_{\max}=2$), blind \textbf{B1} duplicates reflog audit lines on $5/6$ histories and naive \textbf{B5} fails ($0/6$) by exhausting its read cap on guarded refs, whereas both guard-aware \textbf{B5+} and \textbf{P} skip guarded refs and complete $6/6$ histories in at most $2$ \texttt{show-ref} calls. Under pure-$U$ at $d_{\max}=2 < \lceil\log_2 6\rceil$, \textbf{P} emits a verified \texttt{UNSAT\_BOUNDED} certificate and blocks safely ($0$ duplicates); under content-addressed identical \texttt{blob\_oid}, Git's \texttt{oideq} short-circuit allows $6/6$ zero-read completion.

\begin{table}[t]
\centering
\scriptsize
\setlength{\tabcolsep}{4.2pt}
\caption{Recovery performance on the 288-cell switched-tool factorial grid and the 120 sealed random task families ($n\in\{4,6,8\}$). Rates are percentages; Read Cost and Disclosed Objects are means over instances solved by each method. \texttt{B4} marks non-$G$ cells N/A (50.0\% of grid).}
\label{tab:main_results}
\resizebox{\textwidth}{!}{%
\begin{tabular}{@{}lcccccccc@{}}
\toprule
 & \multicolumn{2}{c}{Factorial Grid (288 cells)} & \multicolumn{6}{c}{Sealed Task Families (120 families; 103 solvable)} \\
\cmidrule(lr){2-3} \cmidrule(l){4-9}
Method & Guar.\ \% & Dup.\ \% & Guar.\ \% & Solv.\ Cov.\ \% & Dup.\ \% & False Claim \% & Read Cost & Disclosed \\
\midrule
B0: Stop \& escalate & 33.3 & 0.0 & 0.0 & 0.0 & 0.0 & 0.0 & --- & --- \\
B1: Blind fallback execution & 75.0 & 25.0 & 4.2 & 4.9 & 95.8 & 70.1 & 0.00 & 0.00 \\
B2: Endpoint-local request key & 75.0 & 25.0 & 4.2 & 4.9 & 95.8 & 70.1 & 0.00 & 0.00 \\
B3: Grant ledger + local outbox & 75.0 & 25.0 & 4.2 & 4.9 & 95.8 & 70.1 & 0.00 & 0.00 \\
B4: Shared / resumable $G$ only & 50.0 & 0.0 & 1.7 & 1.9 & 0.0 & 0.0 & 0.00 & 0.00 \\
B5: Read all permitted items + patch & 79.2 & 0.0 & 68.3 & 79.6 & 0.0 & 0.0 & 2.43 & 5.06 \\
B5+: Guard-aware early-stop read & 79.2 & 0.0 & 77.5 & 90.3 & 0.0 & 0.0 & 2.19 & 2.96 \\
B6: Greedy minimax world-split & 79.2 & 0.0 & 74.2 & 86.4 & 0.0 & 0.0 & 2.15 & 3.89 \\
B7: Unreduced per-world AND/OR & --- & --- & 85.8 & 100.0 & 0.0 & 0.0 & 1.72 & 2.44 \\
P ($-$Read): Conformant $(L,H)$ only & 75.0 & 0.0 & 5.8 & 6.8 & 0.0 & 0.0 & 0.00 & 0.00 \\
P ($-$Mixed): Downgrade mixed $G\to U$ & 79.2 & 0.0 & 74.2 & 86.4 & 0.0 & 0.0 & 2.22 & 3.21 \\
\midrule
\textbf{P: Full certified $(L,H)$ synthesis} & 79.2 & 0.0 & 85.8 & 100.0 & 0.0 & 0.0 & 1.72 & 2.44 \\
\bottomrule
\end{tabular}%
}
\end{table}

\subsection{RQ2: Minimum Observation Cost and Privacy Footprint under Tight Budgets}
\label{sec:eval_rq2}

\begin{figure}[t]
\centering
\includegraphics[width=\textwidth]{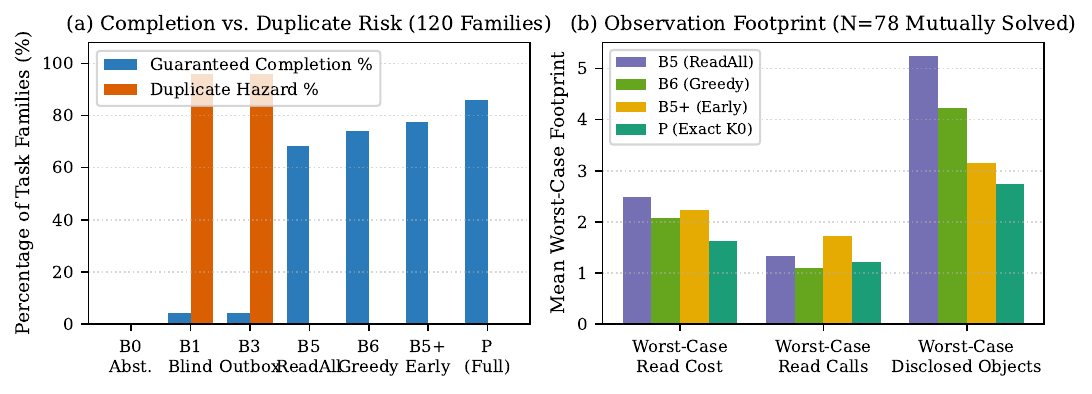}
\caption{Results on the \MainTotalFamilies{} sealed task families: (a)~guaranteed completion versus duplicate hazard across baselines (including guard-aware early-stopping \textbf{B5+}) and \textbf{P}; (b)~mean worst-case read cost, query calls, and disclosed recipient objects across mutually solved families.}
\label{fig:frontier}
\end{figure}

The separation between exact synthesis (\textbf{P}) and strong sequential heuristics (\textbf{B5+}, \textbf{B6}) emerges on the \MainTotalFamilies{} sealed task families where read budgets are constrained ($d_{\max} < n$), composite actions mix $U$ and $G$ across overlapping subsets, group-count queries compete with item checks, and full snapshots carry higher cost and full-batch privacy exposure (Table~\ref{tab:main_results}, right; Figure~\ref{fig:frontier}).

Across the \MainTotalFamilies{} families (\MainSolvableFamilies{} solvable), blind/outbox-only execution (\textbf{B1}--\textbf{B3}) duplicates side effects on \MainBOneDup{} of families. Adding guard-aware $(L, H)$ early stopping lifts sequential engineering completion from \MainBFiveGC{} (\textbf{B5}) to \MainBFivePlusGC{} (\textbf{B5+}), surpassing greedy minimax world-splitting \textbf{B6} (\MainBSixGC{}). Exact synthesis \textbf{P} reaches \MainPGC{} ($100.0\%$ of solvable families, $0.0\%$ duplicates), still outperforming \textbf{B5+} by $+\BootPMinusBFivePlusGC{}$ ($95\%$ paired bootstrap CI: $[\BootPMinusBFivePlusGCLo{}, \BootPMinusBFivePlusGCHi{}]$; $+\BootPMinusBFiveGC{}$ over \textbf{B5}, CI: $[\BootPMinusBFiveGCLo{}, \BootPMinusBFiveGCHi{}]$) because sequential rules cannot coordinate group-count disambiguation or multi-step composite $(U, G)$ write plans across branches. On the $\BootMutuallySolvedBFivePlusCount{}$ families solved by both \textbf{P} and \textbf{B5+}, \textbf{P} lowers mean worst-case read cost from $\BootBFivePlusReadMean{}$ to $\BootPReadOnBFivePlusMean{}$ ($\Delta = \BootPMinusBFivePlusReadDiff{}$, $95\%$ CI: $[\BootPMinusBFivePlusReadLo{}, \BootPMinusBFivePlusReadHi{}]$), while against \textbf{B5} ($\BootMutuallySolvedCount{}$ mutually solved families) it cuts worst-case disclosed objects from $\BootBFiveDisclosedMean{}$ to $\BootPDisclosedMean{}$ ($\Delta = \BootPMinusBFiveDiscDiff{}$).

\subsection{RQ3: Apples-to-Apples Efficiency of the \texorpdfstring{$(L, H)$}{(L, H)} Reduction}
\label{sec:eval_rq3}

\begin{figure}[t]
\centering
\includegraphics[width=\textwidth]{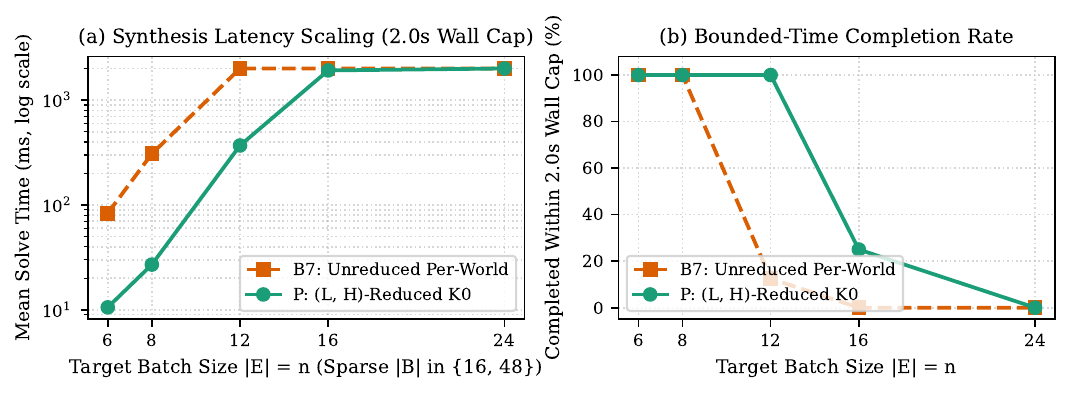}
\caption{Apples-to-apples scaling comparison of $(L, H)$-reduced synthesis (\textbf{P}) versus unreduced per-world exact search (\textbf{B7}) under an identical state counter and $2.0$\,s per-instance wall-clock cap ($|B| \in \{16, 48\}$).}
\label{fig:scaling}
\end{figure}

On every instance completed by both methods across exhaustive calibration, the \MainTotalFamilies{} task families, and the scaling benchmark, \textbf{P} and unreduced belief-space AND/OR search (\textbf{B7}) produce identical verdicts, optimal worst-case read costs, and policy trees. To ensure a strict apples-to-apples comparison, both solvers share the identical state-expansion definition ($1$ per belief-tree node plus $1$ per popped Dijkstra write state) and run under an identical $2.0$\,s per-instance wall-clock limit over sparse candidate belief sets ($|B| \in \{16, 48\}$; Figure~\ref{fig:scaling}). At $n = 8$, cross-branch $(L, H)$ memoization reduces expanded states from $\ScaleNEightBSevenNodes{}$ to $\ScaleNEightPNodes{}$ ($\ScaleNEightStateRatio{}\times$), while replacing per-world vector transitions with bitmask transitions cuts inner transition operations by $\ScaleNEightWorldOpRatio{}\times$, lowers peak traced memory from $\ScaleNEightBSevenKiB{}$\,KiB to $\ScaleNEightPKiB{}$\,KiB, and yields an $\ScaleNEightSpeedup{}\times$ paired wall-clock speedup ($\ScaleNSixSpeedup{}\times$ at $n=6$). At $n = 12$, \textbf{P} completes all $\ScaleNTwelvePCompleted/\ScaleNTwentyFourTotal$ instances within $2.0$\,s whereas \textbf{B7} completes $\ScaleNTwelveBSevenCompleted/\ScaleNTwentyFourTotal$; at $n = 16$, \textbf{P} completes $\ScaleNSixteenPCompleted/\ScaleNTwentyFourTotal$ vs.\ $\ScaleNSixteenBSevenCompleted/\ScaleNTwentyFourTotal$ for \textbf{B7}; and at $n = 24$, outer query branching hits the $2.0$\,s wall-clock cap for both ($\ScaleNTwentyFourPCompleted/\ScaleNTwentyFourTotal$), returning verified \texttt{UNKNOWN} certificates (\texttt{T13}). Independent certificate verification averages $\ScaleMeanVerifyMs{}$\,ms at $n = 12$.

\subsection{Contract-Boundary Violations and RQ4 Frontier Model Decomposition}
\label{sec:eval_rq4}

\paragraph{Boundary violations.}
Table~\ref{tab:violations} reports our seven multi-process assumption-violation suites (kept strictly outside $\sys$ theorem validation). Explicit boundary signals checked end-to-end by \texttt{RecoveryGateway}---grant-identity collision (\texttt{V2}), mid-read snapshot-ID drift (\texttt{V4}), expired deduplication/certificate TTL both prior to planning and mid-observation prior to write dispatch (\texttt{V6}), and unfenced in-flight workers (\texttt{V7})---are blocked $100\%$ of the time with zero external writes. Conversely, unannounced sink key eviction without an adapter TTL (\texttt{V6} unprobed column), a false $G$ declaration over a split-transaction bug (\texttt{V1}), an omitted \texttt{RPUSH} notification stream (\texttt{V3}), and \emph{silent eventual-consistency read lag} (\texttt{V5}) cause $100\%$ duplicate damage when unprobed. In \texttt{V5}, under $|w^*|=2$ on $\{A,B,C,D\}$, two lagging \texttt{false} reads on $A$ and $B$ collapse the belief set to the valid singleton $\{C,D\}$, causing the leaf plan to re-send $A$ and $B$ without issuing a third read---confirming why $\sys$'s guarantee is explicitly conditional on strong/quorum read snapshots and black-box preflight probes ($100\%$ detection on \texttt{V1}--\texttt{V3}).

\begin{table}[t]
\centering
\small
\caption{Assumption-violation stress suite (kept strictly outside K0 theorem validation). Preflight Probe \% reports black-box contract audit detection; Runtime Blocked \% and Unprobed Damage \% measure runtime behavior when the violated assumption is injected directly.}
\label{tab:violations}
\resizebox{\textwidth}{!}{%
\begin{tabular}{@{}lcccc@{}}
\toprule
Injected Contract / Boundary Violation & Trials & Preflight Probe \% & Runtime Blocked \% & Unprobed Damage \% \\
\midrule
False shared-G declaration (split-tx bug) & 10 & 100 & 0 & 100 \\
Wrong identity merge across distinct grants & 10 & 100 & 100 & 0 \\
Omitted notification side effect (SADD + RPUSH) & 10 & 100 & 0 & 100 \\
Snapshot drift during OBSERVING & 10 & 0 & 100 & 0 \\
Silent replica read lag (false on committed items) & 10 & 0 & 0 & 100 \\
Deduplication window expiry / premature key eviction ($>300$\,s) & 10 & 100 & 100 & 100 \\
Unfenced old worker late commit (Proposition 1 regime) & 10 & 100 & 100 & 100 \\
\bottomrule
\end{tabular}%
}
\end{table}

\begin{table}[t]
\centering
\scriptsize
\setlength{\tabcolsep}{3.8pt}
\caption{Frontier LLM recovery proposals across $N=24$ frozen public instances (18 solvable = $75.0\%$, 6 impossible/unclosed = $25.0\%$; hidden worlds withheld; 291 total live CLI calls = $96+96+96+3$). Condition~2 supplies normalized $(U,G)$ contracts with the identical count receipt as Condition~1 (without pre-enumerating $B$), isolating contract normalization from belief enumeration.}
\label{tab:rq4_models}
\resizebox{\textwidth}{!}{%
\begin{tabular}{@{}lcccccc@{}}
\toprule
Condition / Model & Bad JSON & Abstain \% & Unprot.\ GC \% & Unprot.\ Dup.\ \% & Adm.-Only GC \% & Adm.\ + K0 GC \% \\
\midrule
1. Raw MCP prose + count receipt --- \texttt{gpt-5.3-codex} (48 calls) & 2.1 & 39.6 & 58.3 & 0.0 & 52.1 & 75.0 \\
1. Raw MCP prose + count receipt --- \texttt{grok-4.7} (48 calls) & 8.3 & 37.5 & 54.2 & 0.0 & 50.0 & 75.0 \\
\emph{1. Raw MCP prose + count receipt --- Combined (96 calls, 24 cases)} & 5.2 & 38.5 & 56.2 & 0.0 & 51.0 & 75.0 \\
\midrule
2. Normalized $(U,G)$ + count receipt (no $B$) --- \texttt{gpt-5.3-codex} (48 calls) & 6.2 & 25.0 & 66.7 & 0.0 & 60.4 & 75.0 \\
2. Normalized $(U,G)$ + count receipt (no $B$) --- \texttt{grok-4.7} (48 calls) & 0.0 & 25.0 & 75.0 & 0.0 & 70.8 & 75.0 \\
\emph{2. Normalized $(U,G)$ + count receipt (no $B$) --- Combined (96 calls, 24 cases)} & 3.1 & 25.0 & 70.8 & 0.0 & 65.6 & 75.0 \\
\midrule
3. Full K0 spec ($(U,G)$ + enumerated $B$) --- \texttt{gpt-5.3-codex} (48 calls) & 2.1 & 25.0 & 72.9 & 0.0 & 66.7 & 75.0 \\
3. Full K0 spec ($(U,G)$ + enumerated $B$) --- \texttt{grok-4.7} (48 calls) & 0.0 & 25.0 & 75.0 & 0.0 & 72.9 & 75.0 \\
\emph{3. Full K0 spec ($(U,G)$ + enumerated $B$) --- Combined (96 calls, 24 cases)} & 1.0 & 25.0 & 74.0 & 0.0 & 69.8 & 75.0 \\
\midrule
4. Closed-loop 1-retry (48 traj.: 45 reused + 3 repair calls) & 0.0 & 25.0 & 75.0 & 0.0 & 75.0 & 75.0 \\
\bottomrule
\end{tabular}%
}
\end{table}

\begin{figure}[t]
\centering
\includegraphics[width=\textwidth]{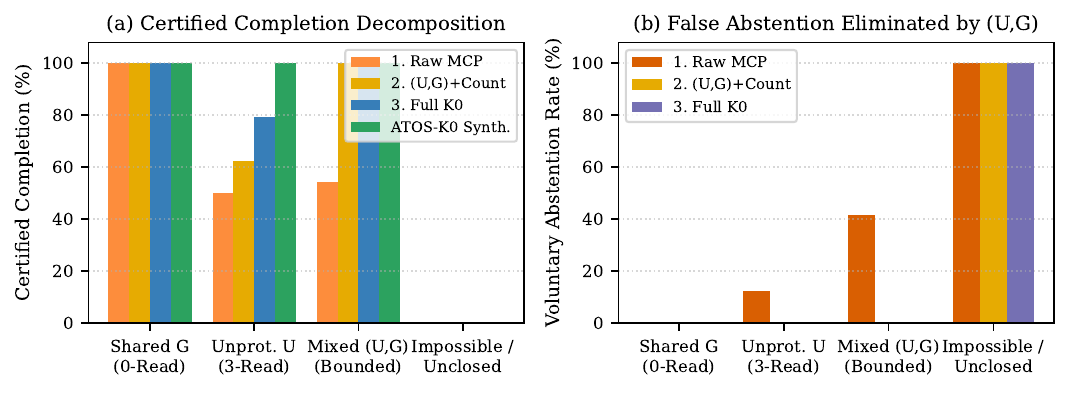}
\caption{Three-step decomposition across $N=\RQFourUniqueCases$ public instances (\texttt{gpt-5.3-codex} and \texttt{grok-4.7}, \RQFourLiveCLICalls{} total live CLI calls): (a)~normalizing prose schemas into $(U, G)$ contracts without enumerating worlds (Condition~2) accounts for most of the open-loop completion gain; (b)~$(U, G)$ normalization alone eliminates the \RQFourMCPMixedFalseAbstain{} false-abstention rate on mixed contracts.}
\label{fig:rq4}
\end{figure}

\paragraph{Frontier LLM decomposition (\RQFourLiveCLICalls{} live CLI calls across $N=\RQFourUniqueCases$ cases).}
Finally, Table~\ref{tab:rq4_models} and Figure~\ref{fig:rq4} evaluate OpenAI \texttt{gpt-5.3-codex} and xAI \texttt{grok-4.7} across $N=\RQFourUniqueCases$ frozen public instances ($18$ solvable, $6$ provably impossible or unclosed; $2$ repetitions per model per open-loop condition; hidden worlds withheld). To avoid confounding contract parsing with belief enumeration, we execute three $96$-call open-loop conditions ($288$ live calls) plus a $48$-trajectory single-retry closed-loop check initialized from round-1 outputs of Condition~3 ($\RQFourClosedReused$ already-valid trajectories reused without re-querying the model plus $\RQFourClosedRepairCalls$ live repair calls, totaling $\RQFourLiveCLICalls$ live CLI calls):
\begin{enumerate}[leftmargin=1.8em,itemsep=2pt]
\item \textbf{Condition 1 (Raw MCP prose + count receipt):} Documented HTTP/SQS/Redis tool descriptions and the fenced termination count receipt. Both models respect the zero-duplicate instruction ($0.0\%$ duplicates, $100\%$ abstention on impossible cases), but certified completion reaches only \RQFourMCPAdmOnlyGC{} (\ModelGPTMCPAdmGC{} for \texttt{gpt-5.3-codex}, \ModelGrokMCPAdmGC{} for \texttt{grok-4.7}) due to a \RQFourMCPMixedFalseAbstain{} false-abstention rate on solvable mixed-protection cases and unverifiable/truncated trees on pure-$U$ cases (\RQFourMCPUAdmOnlyGC{}).
\item \textbf{Condition 2 (Normalized $(U, G)$ + identical count receipt, no enumerated $B$):} Keeping the count receipt unchanged while replacing prose descriptions with explicit $(U, G)$ sets lifts certified completion to \RQFourUGOnlyAdmGC{}---a case-clustered gain of $+\RQFourBootUGMinusMCP{}$ across the $N=\RQFourUniqueCases$ tasks ($95\%$ paired bootstrap CI: $[\RQFourBootUGMinusMCPLo{}, \RQFourBootUGMinusMCPHi{}]$)---and drops false abstentions on mixed contracts from \RQFourMCPMixedFalseAbstain{} to \RQFourUGOnlyMixedAbstain{} (\RQFourUGOnlyMixedGC{} solved).
\item \textbf{Condition 3 (Full K0 spec: $(U, G)$ + enumerated $B$) and Condition 4 (+1 verifier feedback / $\sys$):} Explicitly enumerating candidate worlds $B$ adds a smaller $+\RQFourBootKZeroMinusUG{}$ ($95\%$ CI: $[\RQFourBootKZeroMinusUGLo{}, \RQFourBootKZeroMinusUGHi{}]$, reaching \RQFourAdmOnlyGC{}), with remaining open-loop rejections caused by redundant third queries on already-collapsed $4$-choose-$2$ branches. One round of verifier counterexample feedback ($\RQFourClosedRepairCalls$ repair calls) or deterministic $\sys$ synthesis reaches \RQFourAdmPlusKZeroGC{} overall (\RQFourAdmPlusKZeroSolvable{} of solvable cases) with $0.0\%$ duplicates.
\end{enumerate}

\section{Limitations, Threats to Validity, and Conclusion}
\label{sec:limitations}

\paragraph{Contract-conditional guarantees and external validity.}
Although our contract catalog grounds every mechanism in public specifications~\citep{ietf2024idempotency,awssqs2026batch,resend2025batch,redis2026sadd} and executes end-to-end recovery over native \texttt{git 2.56.1} repositories (Table~\ref{tab:git_e2e}), our process-isolated SQLite service and SQS FIFO window server are local harness implementations, and Redis operations run against \texttt{fakeredis} rather than a distributed cluster. Certificates validate policy correctness \emph{relative to} the declared adapter model, not external server honesty: as Table~\ref{tab:violations} shows, if an adapter falsely declares $G$ over a split-transaction bug (\texttt{V1}), omits an unguarded side-effect channel (\texttt{V3}), serves silently lagging reads (\texttt{V5}), or evicts deduplication keys before its declared TTL (\texttt{V6}), external duplicates still occur unless caught by black-box preflight probes or quorum reads. Moreover, when per-item reads are cheap, unconstrained, and paired with non-overlapping single-item guards, our guard-aware sequential baseline (\textbf{B5+}) already matches $\sys$ (Tables~\ref{tab:git_e2e}--\ref{tab:main_results}); $\sys$'s synthesis advantage specifically targets constrained read/privacy budgets and overlapping composite $(U, G)$ contracts.

\paragraph{Strong closure, single-writer scope, and scaling ceiling.}
$\sys$ restricts write synthesis to closed histories ($\mathsf{closed}=\mathsf{true}$) under a single fenced recovery writer, deterministic snapshot reads, and commutative target sets without cross-item ordering constraints. When an older worker remains unfenced, $\sys$ returns \texttt{UNKNOWN} and halts (\texttt{T08}, \texttt{V7})---consistent with Proposition~1 of \citet{li2026limbo}. Extending synthesis to bounded-delay in-flight commits, epoch-fenced conditional writes, and multi-agent concurrent delegation belongs to future work. Computationally, under an identical $2.0$\,s wall-clock cap, $(L, H)$ reduction extends exact solvability from $n=8$ (\textbf{B7}) through $n=12$ ($\ScaleNTwelvePCompleted/\ScaleNTwentyFourTotal$) and partial $n=16$ ($\ScaleNSixteenPCompleted/\ScaleNTwentyFourTotal$), while hitting the $2.0$\,s cap at $n=24$ and returning verified \texttt{UNKNOWN}; larger batches require hierarchical batch partitioning or per-item shared keys ($G$), where $F(B,0)=0$ scales linearly.

\paragraph{Model evaluation scope.}
Our LLM study executes \RQFourLiveCLICalls{} live CLI calls across two frontier models (\texttt{gpt-5.3-codex} and \texttt{grok-4.7}) on $N=\RQFourUniqueCases$ structured instances ($2$ repetitions per open-loop condition, clustered by case). Smaller open-weight models or multi-turn agents without explicit zero-duplicate instructions may exhibit substantially higher duplicate rates~\citep{li2026limbo}, and production SaaS APIs with undocumented side effects require empirical contract auditing beyond static OpenAPI schemas. All raw prompts, model outputs, and benchmark parameters are frozen in our repository for deterministic offline regrading.

\paragraph{Conclusion.}
Safe cross-tool recovery after partial batch execution does not always require reconstructing the exact failure history, nor can it rely on endpoint-local request keys or local outboxes alone. By characterizing fixed-plan validity solely through $(L(B), H(B))$, isolating minimal conflict sets where pairwise compatibility fails, and pairing bounded minimax synthesis with zero-shared-code verification of both conditional policies and refutation DAGs, $\sys$ provides a precise, machine-checkable foundation for reasoning about what an agent must know before switching tools.

\appendix
\section{Complete Mathematical Proofs}
\label{app:proofs}

\subsection{Proof of Theorem~\ref{thm:projection} (Fixed-Plan Projection Characterization)}
\label{app:proof_thm1}

\begin{proof}
Let $B \subseteq 2^E$ be nonempty, and let $\pi = (a_1, \dots, a_m)$ consist of permitted actions with $\mathsf{extra}(a_t) = \emptyset$ within $(W_{\max}, C_W)$. Because the transition function $\tau_{a_t}$ in Equation~\eqref{eq:transition} updates each coordinate $e \in E$ solely as a function of $c_e^{(t-1)}$ and the membership of $e$ in the disjoint sets $U(a_t)$ and $G(a_t)$, the condition that $\forall w \in B, \forall t \le m: c_e^{(t)}(w) \le 1$ and $c_e^{(m)}(w) = 1$ holds across all $e \in E$ if and only if it holds independently for each fixed $e \in E$.

Fix an arbitrary $e \in E$, and let $\sigma = \mathsf{proj}_e(\pi) = (\sigma_1, \dots, \sigma_r) \in \{U, G\}^r$ be the subsequence of steps touching $e$, occurring at indices $1 \le t_1 < t_2 < \dots < t_r \le m$. At all other steps, $c_e$ remains unchanged.

\textbf{($\Rightarrow$ Necessity.)} Assume $\pi$ is valid for $B$.
\begin{itemize}[leftmargin=1.8em,itemsep=2pt]
\item \emph{Case 1: $r = 0$ ($\sigma = \varepsilon$).} Then $c_e^{(m)}(w) = c_e^{(0)}(w)$ for every $w \in B$. Terminal completion requires $c_e^{(0)}(w) = 1$ for all $w \in B$, i.e., $e \in w$ for all $w \in B$, hence $e \in \bigcap_{w \in B} w = L(B)$.
\item \emph{Case 2: $r \ge 1$ and $\sigma$ contains no $U$.} Then $\sigma \in G^+$, satisfying Condition~2 immediately.
\item \emph{Case 3: $r \ge 1$ and $\sigma$ contains at least one $U$.} Let $j \in \{1, \dots, r\}$ be the first position in $\sigma$ with $\sigma_j = U$. Suppose for contradiction that $j > 1$. Since $B \neq \emptyset$, pick any $w_0 \in B$. After step $t_1$ ($\sigma_1 = G$), $c_e^{(t_1)}(w_0) = \max(1, c_e^{(0)}(w_0)) \ge 1$. Because both $U$ and $G$ are non-decreasing on $\mathbb{N}$, $c_e^{(t_j - 1)}(w_0) \ge 1$, so $\sigma_j = U$ yields $c_e^{(t_j)}(w_0) = c_e^{(t_j - 1)}(w_0) + 1 \ge 2$, contradicting prefix safety. Hence $j = 1$ ($\sigma_1 = U$). Next, if $e \in H(B) = \bigcup_{w \in B} w$, there exists $w_1 \in B$ with $e \in w_1$, so $c_e^{(0)}(w_1) = 1$ and $c_e^{(t_1)}(w_1) = 1 + 1 = 2$, again contradicting prefix safety; thus $e \notin H(B)$. Finally, after $t_1$, $c_e^{(t_1)}(w) = 0 + 1 = 1$ for all $w \in B$. By the same monotonicity argument, no later symbol $\sigma_k$ ($k > 1$) can equal $U$ without raising $c_e^{(t_k)}(w) \ge 2$. Therefore $\sigma_k = G$ for all $k > 1$, so $\sigma \in U G^*$ and $e \notin H(B)$, establishing Condition~3.
\end{itemize}

\textbf{($\Leftarrow$ Sufficiency.)} Conversely, suppose $\sigma = \mathsf{proj}_e(\pi)$ satisfies one of Conditions 1--3, and let $w \in B$ be arbitrary (so $c_e^{(0)}(w) \in \{0, 1\}$):
\begin{itemize}[leftmargin=1.8em,itemsep=2pt]
\item Under Condition~1 ($\sigma = \varepsilon, e \in L(B)$), $e \in w$, so $c_e^{(t)}(w) = 1$ for all $t \in \{0, \dots, m\}$.
\item Under Condition~2 ($\sigma \in G^+$), $c_e^{(t)}(w) \in \{0, 1\}$ before $t_1$, and $c_e^{(t)}(w) = \max(1, c_e^{(0)}(w)) = 1$ for all $t \ge t_1$ (since $r \ge 1$, $t_1 \le m$).
\item Under Condition~3 ($\sigma \in U G^*, e \notin H(B)$), $e \notin w$, so $c_e^{(0)}(w) = 0$. At $t_1$, $\sigma_1 = U$ sets $c_e^{(t_1)}(w) = 1$, and every subsequent $G$ preserves $\max(1, 1) = 1$.
\end{itemize}
In all three cases, $\forall t: c_e^{(t)}(w) \le 1$ and $c_e^{(m)}(w) = 1$. Taking the conjunction over $e \in E$ completes the proof.
\end{proof}

\subsection{Proof of Corollary~\ref{cor:lh_search} (\texorpdfstring{$(L, H)$}{(L, H)} State Collapse and Complexity Bounds)}
\label{app:proof_cor1}

\begin{proof}
Conditions 1--3 of Theorem~\ref{thm:projection} reference $B$ solely through membership in $L(B)$ and $H(B)$, so any two nonempty belief sets $B_1, B_2$ with $(L(B_1), H(B_1)) = (L(B_2), H(B_2))$ admit the exact same valid write plans with identical costs.

For step-by-step forward search, let $B_t = \{\tau_{a_t}(\cdots \tau_{a_1}(\mathbf{1}_w)\cdots) : w \in B\}$ after an admissible prefix $(a_1, \dots, a_t)$ whose counts remain in $\{0, 1\}^E$. By induction on $t$ with $S_t = \bigcup_{k=1}^t (U(a_k) \cup G(a_k))$:
\begin{itemize}[leftmargin=1.8em,itemsep=2pt]
\item At $t = 0$, $S_0 = \emptyset$ gives $L_0 = L(B)$ and $H_0 = H(B)$.
\item Suppose $L_t = L_0 \cup S_t$ and $H_t = H_0 \cup S_t$. Applying $a_{t+1}$ preserves $\{0,1\}^E$ across all worlds iff no world has $c_e^{(t)}(w) = 1$ for any $e \in U(a_{t+1})$, which is equivalent to $U(a_{t+1}) \cap H_t = \emptyset$. When $U(a_{t+1}) \cap H_t = \emptyset$, every $e \in U(a_{t+1})$ transitions $0 \to 1$ in all worlds and every $e \in G(a_{t+1})$ transitions $\{0,1\} \to 1$ in all worlds, leaving all other coordinates unchanged. Hence $L_{t+1} = L_t \cup U(a_{t+1}) \cup G(a_{t+1}) = L_0 \cup S_{t+1}$ and $H_{t+1} = H_t \cup U(a_{t+1}) \cup G(a_{t+1}) = H_0 \cup S_{t+1}$.
\end{itemize}
Terminal completion ($\forall w \in B, \forall e \in E: c_e^{(m)}(w) = 1$) holds iff $L_m = E$. Furthermore, because $L_t \subseteq H_t$ always holds, $(U(a) \cup G(a)) \setminus L_t = \emptyset$ implies $U(a) \cup G(a) \subseteq L_t \subseteq H_t$, so $(L_{t+1}, H_{t+1}) = (L_t, H_t)$ while step count increases by $1$ and cost increases by $\mathsf{cost}(a) > 0$; deleting $a$ from any valid plan preserves validity and strictly lowers cost and length. Thus every kept step strictly enlarges $L_t$, bounding plan length by $|E \setminus L_0| \le |E|$. Globally, each $e \in E$ satisfies $(e \in L, e \in H) \in \{(0,0), (0,1), (1,1)\}$, giving $3^{|E|}$ pairs; from a fixed $(L_0, H_0)$, both $L_t$ and $H_t$ are determined by $S_t \setminus L_0 \subseteq E \setminus L_0$, giving at most $2^{|E \setminus L_0|}$ reachable states.
\end{proof}

\subsection{Proof of Proposition~\ref{prop:three_way} and Theorem~\ref{thm:conflict}}
\label{app:proof_conflict}

\begin{proof}[Proof of Proposition~\ref{prop:three_way}]
For $B = \{\{a\}, \{b\}, \{c\}\}$, we have $L(B) = \emptyset$ and $H(B) = \{a, b, c\} = E$. Every action $t_i \in \{t_a, t_b, t_c\}$ has $U(t_i) = \{i\} \subseteq H(B)$, so $U(t_i) \cap H(B) = \{i\} \neq \emptyset$ violates admissibility at step $1$; meanwhile the empty plan $\varepsilon$ leaves $L_0 = \emptyset \neq E$. Thus no valid fixed write plan exists for $B$. For any two-world subset $\{ \{i\}, \{j\} \}$ ($i \neq j$), let $k$ be the unique element of $E \setminus \{i, j\}$; then $H_0 = \{i, j\}$, $U(t_k) = \{k\} \cap H_0 = \emptyset$, and $L_1 = \emptyset \cup \{k\} \cup \{i, j\} = E$, so $[t_k]$ is a valid 1-step plan. Finally, querying $\mathsf{has}(a)$ yields $B_{\mathsf{true}} = \{\{a\}\}$ (solved by $[t_b]$ since $b \notin \{a\}$) and $B_{\mathsf{false}} = \{\{b\}, \{c\}\}$ (solved by $[t_a]$ since $a \notin \{b, c\}$).
\end{proof}

\begin{proof}[Proof of Theorem~\ref{thm:conflict}]
Fixed-plan infeasibility is upward-closed: if $C \subseteq B_{\text{leaf}}$ has no valid write plan, then no plan can be valid simultaneously on all worlds of $B_{\text{leaf}} \supseteq C$ (necessity). Conversely, if a reachable leaf $B_{\text{leaf}}$ is infeasible, finite deletion of worlds from $B_{\text{leaf}}$ (stopping if $|C_{\text{cur}}| = 1$) that preserves infeasibility terminates at a nonempty subset $C \subseteq B_{\text{leaf}} \subseteq B$ whose every nonempty proper subset is feasible---a minimal conflict set of $B$ (sufficiency). Moreover, because upward closure ensures that if $|C_{\text{cur}}| > 1$ and $C_{\text{cur}} \setminus \{w\}$ is infeasible then $C_{\text{cur}} \setminus \{w\}$ still contains at least one minimal conflict set, confirming initial infeasibility of $B$ ($1$ call) and iterating once over the elements of $B$ while $|C_{\text{cur}}| > 1$ performs at most $|B| + 1$ calls to the $(L, H)$ write solver and returns an inclusion-minimal conflict set.
\end{proof}

\subsection{Proof of Theorem~\ref{thm:synthesis} (Bounded Conditional Synthesis and Canonical Regimes)}
\label{app:proof_thm3}

\begin{proof}
We proceed by induction on the read-step bound $d \ge 0$.
For $d = 0$, no queries may be executed, so a policy tree of depth $0$ is a single leaf plan $\pi$; by Corollary~\ref{cor:lh_search}, such a $\pi$ exists iff $(L(B), H(B))$ admits a valid write plan, in which case worst-case read cost is $0$, and $+\infty$ otherwise.
Assume the claim holds for $d - 1 \ge 0$. For budget $d$, if $(L(B), H(B))$ already admits a valid write plan, a depth-$0$ leaf achieves read cost $0$, which is optimal since query costs are strictly positive. Otherwise any valid tree of depth $\le d$ must root at some permitted query $q$. If $|q(B)| = 1$, the single child has the identical belief set $B$ with strictly smaller budget $d - 1$, which cannot improve on rooting directly at that child's optimal subtree; hence restricting to informative queries $\mathcal{Q}_{\text{inf}}(B)$ is lossless. For any $q \in \mathcal{Q}_{\text{inf}}(B)$, every branch $v \in q(B)$ is nonempty (realizable by some $w \in B$) and must be solved within depth $d - 1$, incurring worst-case read cost $\mathsf{cost}(q) + \max_{v \in q(B)} F(\{w \in B : q(w) = v\}, d - 1)$ by the inductive hypothesis. Minimizing over $q \in \mathcal{Q}_{\text{inf}}(B)$ establishes bounded soundness, completeness, and minimax optimality.

For the three regimes: (1)~When $G(a) = \emptyset$ for all $a \in \mathcal{A}$, Theorem~\ref{thm:projection} permits only Conditions~1 ($e \in L(B_{\text{leaf}})$) and~3 ($e \notin H(B_{\text{leaf}})$), forcing $H(B_{\text{leaf}}) \setminus L(B_{\text{leaf}}) = \emptyset$, i.e., $|B_{\text{leaf}}| = 1$; since binary queries split $B$ into at most $2^k$ leaves at depth $k$, worst-case depth satisfies $k \ge \lceil \log_2 |B| \rceil$ and cost satisfies $F(B, d) \ge c_{\min} \lceil \log_2 |B| \rceil$. (2)~When permitted $G$-actions with $\mathsf{extra}(a)=\emptyset$ cover $E \setminus L(B)$ within $(W_{\max}, C_W)$, Condition~2 applies to every $e \notin L(B)$, giving $F(B, 0) = 0$. (3)~When $E = E_U \sqcup E_G$ with single-item $U$ on $E_U$ and single-item $G$ on $E_G$, leaf feasibility holds iff $(H(B_{\text{leaf}}) \setminus L(B_{\text{leaf}})) \cap E_U = \emptyset$, allowing multiple worlds differing only on $E_G$ to share one leaf.
\end{proof}

\section{Reproduction Commands and Artifact Inventory}
\label{app:reproduce}

All software, schemas, manifests, captured model responses, and plotting scripts live in the standalone repository (\CodeURL). From a clean checkout with Python 3.12+:

\begin{verbatim}
python -m venv .venv
.venv/Scripts/python -m pip install -r requirements.txt
python -m atos check --instance examples/three-way.json --out run/
python -m atos verify --instance examples/three-way.json --certificate run/cert.json
python -m atos test --suite acceptance --offline
python -m atos bench --manifest all --offline --out results/
python -m atos reproduce --from results/ --out paper/generated/
python paper/make_arxiv.py
\end{verbatim}

The file \texttt{paper/claims.csv} maps every theorem, table, figure, and quantitative claim in the manuscript to its exact proof label, \texttt{pytest} test identifier, or JSON field and SHA-256 digest in \texttt{results/}.

\end{document}